\documentclass[a4paper]{article}
\usepackage{ISCSLP2026}
\usepackage{ifthen}
\usepackage{CJKutf8}
\usepackage{xurl}

\newboolean{blind}
\setboolean{blind}{false} 
\title{Lightweight Structured Chain-of-Thought Learning for Low-Resource Taiwanese Hokkien ASR}

\name{
  \ifthenelse{\boolean{blind}}
    {Anonymous to ISCSLP}
    {Wei-Jun Mao$^1$, Kuan-Tang Huang$^1$, Tien-Hong Lo$^1$, Yung-Chang Hsu$^2$ and Berlin Chen$^1$}
}

\address{
  \ifthenelse{\boolean{blind}}
    {~}
    {$^1$National Taiwan Normal University, Taiwan \\
     $^2$EZAI, Taiwan \\
     {\small \tt \{614k0014c, 61347002s, teinhonglo, berlin\}@ntnu.edu.tw, mic@ez-ai.com.tw}}
}

\begin{document}

\maketitle
\begin{abstract}
Recent speech language models have made it possible to formulate automatic speech recognition (ASR) as contextual generation, where auxiliary textual cues can guide transcription beyond direct mapping from speech to text. However, explicitly generating chain-of-thought (CoT) reasoning before transcription remains difficult to adopt in low-resource ASR, because it usually requires an external large language model (LLM) to synthesize context for each utterance and sufficient data for the ASR model to learn reliable dependencies between the generated context and the target transcript. To mitigate these limitations, we propose Lightweight Structured Chain-of-Thought ASR (LSCoT-ASR), a simple framework for Taiwanese Hokkien ASR that preserves the idea of reasoning before transcription without relying on free-form context generated by an LLM. The proposed method prepends a compact structured prefix that represents speaking domain, utterance length, and code-switching status, with all tags obtained from transcriptions through deterministic rules. Experiments on the TAT-MOE benchmark show that fine-tuning Qwen3-ASR-0.6B with Low-Rank Adaptation on both the audio encoder and decoder achieves a character error rate of 12.48\%, yielding an 11.4\% relative reduction over a strong audio-LoRA baseline and reaching CER comparable to a fine-tuned Whisper-large-v3 with less than 40\% of its parameters. Ablation results show that structured prefix variants, including an empty placeholder, outperform LLM-generated context, suggesting the benefit stems from the prefix acting as an implicit decoding regularizer rather than its semantic content.
\end{abstract}
\noindent\textbf{Index Terms}:Speech Recognition, Chain-of-Thought, Low-Resource, Taiwanese, LoRA Fine-tuning

\section{Introduction}

Automatic Speech Recognition (ASR) for low-resource languages remains a fundamental challenge in speech processing.
Taiwanese Hokkien (Tâi-gí), a language spoken primarily in Taiwan, exemplifies this challenge: despite its substantial speaker population, publicly available training data remains limited, with the TAT-MOE corpus~\cite{9295019} providing only around 
146 hours of transcribed training speech. Recent efforts have 
explored various approaches for Taiwanese Hokkien and related 
low-resource languages~\cite{yang2026tgasr,lan2026breezetaigi,
peng2026efficient}.

To address data scarcity, prior work has explored 
self-supervised pre-training~\cite{babu2022xlsr128,baevski2020wav2vec2,9585401} and cross-lingual transfer~\cite{conneau2021xlsr,sung-etal-2025-clift} for low-resource ASR. While these 
approaches have shown promise, they primarily focus on the 
acoustic modeling side and do not leverage the linguistic 
reasoning capabilities of modern LLMs. The recent emergence 
of LLM-based ASR systems~\cite{ICLR2024_476ab8f3,chu2023qwenaudio,chu2024qwen2audio,deng-etal-2025-wav2prompt}, which integrate pre-trained 
audio encoders with LLM decoders, opens a new avenue for low-resource speech recognition.

A notable advance is Chain-of-Thought ASR (CoT-ASR)~\cite{deng2026cotasr}, which 
generates explicit contextual reasoning before transcription 
to improve ASR quality. The CoT paradigm~\cite{wei2022cot}, originally 
proposed for text-based LLMs, has been extended to speech 
via pause-token insertion~\cite{ICLR2024_76917808}, 
context-conditioned transcription~\cite{deng2026cotasr},
speech translation~\cite{10890560}, ASR error 
correction~\cite{11249374}, and reasoning during 
inference~\cite{shih2025speechllmthink}. However, CoT-ASR relies on large LLMs to generate free-form 
contextual reasoning; conditioning on such open-ended context 
requires the model to learn complex input-output dependencies, 
which is difficult with limited training data.

In this paper, we investigate whether the CoT-ASR paradigm
can be made tractable for low-resource scenarios with small
speech LLMs. We propose \textbf{Lightweight Structured CoT-ASR (LSCoT-ASR)},
which retains the reason-before-transcribe paradigm but replaces
LLM-generated free-form reasoning with a compact rule-based 
structured prefix encoding three dimensions identified as 
linguistically salient for Taiwanese Hokkien ASR---speaking 
domain, utterance length, and code-switching status. Existing CoT-ASR approaches~\cite{deng2026cotasr} require a 
large LLM to generate free-form reasoning chains for every 
training sample, making annotation costly. In contrast, our 
structured prefix is extractable from transcriptions via simple 
rules, eliminating the need for any LLM-based annotation.
Fine-tuning Qwen3-ASR-0.6B on TAT-MOE with LoRA on both 
encoder and decoder, our method achieves \textbf{12.48\% CER}
(11.4\% relative reduction over a strong audio-LoRA baseline,
$p<0.001$), reaching CER comparable to a fine-tuned Whisper-large-v3 (12.54\%)
with less than 40\% of the parameters.

Ablations show that an empty context placeholder (12.72\% CER) 
achieves nearly identical performance to the full method, 
consistent with findings that structural prompting without 
semantic content can benefit language model 
generation~\cite{ICLR2024_76917808}. More strikingly, free-form 
context from a 14B LLM performs worse (14.31\%) than the 
no-context baseline (14.09\%).
This indicates that, in this low-resource setting, the fixed structural format of the prefix---rather than the semantic reasoning it might be expected to carry---is what benefits transcription.

Our contributions are: Lightweight Structured CoT-ASR, a 
rule-based CoT method that achieves 12.48\% CER on Taiwanese 
Hokkien (11.4\% relative reduction), matching 
fine-tuned Whisper-large-v3 with less than 40\% of the 
parameters; and ablation evidence showing that the structural 
prefix pattern---not its semantic content---drives the 
improvement.

\section{Methodology}
\label{sec:method}
\begin{figure*}[t]
    \centering
    \includegraphics[width=0.85\textwidth]{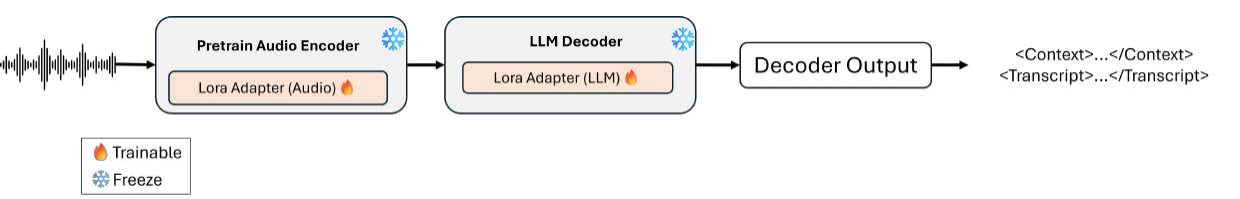}
    \caption{Overview of Lightweight Structured CoT-ASR. The model 
    fine-tunes Qwen3-ASR-0.6B with LoRA on both audio encoder and 
    decoder, generating a structured \texttt{<CONTEXT>} prefix before 
    the \texttt{<TRANSCRIPT>}.}
    \label{fig:framework}
\end{figure*}

As illustrated in Fig.~\ref{fig:framework}, LSCoT-ASR follows 
a \emph{reason-before-transcribe} structure: rather than 
relying on a large LLM to generate free-form context, the 
model generates a compact structured \texttt{<CONTEXT>} prefix 
encoding domain, length, and code-switching information, 
followed by the transcription. All context tags are derived 
from transcriptions via simple rules, requiring no LLM 
inference or human annotation.

\subsection{Qwen3-ASR Backbone}
We adopt \textbf{Qwen3-ASR-0.6B}~\cite{qwen3asr} as our backbone model. It
integrates a pre-trained audio encoder with a 0.6B-parameter Qwen
language model decoder through a cross-modal projection layer.
The encoder consumes log-Mel filterbank features (extracted with
a Whisper-compatible feature extractor) and produces acoustic
representations that the decoder attends to during autoregressive
generation. Although its parameter count is relatively small, direct 
full fine-tuning on limited data risks overfitting; we 
therefore apply parameter-efficient fine-tuning to balance 
adaptation and generalization.
 
\subsection{LoRA Fine-tuning on Audio Encoder and Decoder}
To achieve effective adaptation for Taiwanese Hokkien, we apply
\textbf{Low-Rank Adaptation (LoRA)} \cite{hu2022lora} to both
the audio encoder and the decoder. Following recent findings in
multimodal PEFT \cite{mangrulkar2022peft}, we target the
\texttt{all-linear} modules of both components. This joint
optimization allows the model to align phonetic features of
Taiwanese speech with the linguistic structure of the target
text more effectively than decoder-only tuning.

\subsection{Lightweight Structured CoT Prefix}
\label{sec:cot_prefix}
\textbf{LLM-aided category exploration.} To establish a principled basis for the domain categories,
we prompted Gemini 3.1 Pro with 150 randomly sampled TAT 
transcripts across 5 independent runs to identify recurring 
content categories, yielding four consistent groups: 
\texttt{Dialogue}, \texttt{Proverb}, \texttt{Title}, and 
\texttt{Article}. The scheme was reviewed by a native 
Taiwanese Hokkien speaker before implementation.
We choose three dimensions that are
(i) cheaply extractable from text alone, and (ii) directly
relevant to the dominant error modes of Taiwanese Hokkien ASR:
speaking domain, utterance length, and code-switching status.
\textbf{Domain} captures the speaking style (e.g., colloquial
dialogue vs.\ formal article), which strongly conditions
vocabulary and sentence structure. \textbf{Length} provides a
coarse prior on utterance duration, helping the model calibrate
its decoding horizon. \textbf{Code-switching} flags the presence
of embedded foreign tokens (primarily Mandarin or English), which
are a frequent and especially error-prone phenomenon in Taiwanese
speech~\cite{li2019codeswitch}. Each dimension is a low-cardinality categorical attribute,
making it trivial for the model to learn to predict yet
informative enough to prime the subsequent transcription.

\begin{itemize}
    \item \textbf{Domain} $\in$ \{Dialogue, Article, Proverb,
    Title\}: fixed strings such as section headers are labeled
    \emph{Title}; long sequences ($\geq$25 characters) are labeled
    \emph{Article}; sequences satisfying the proverb criteria
    below are labeled \emph{Proverb}; all others default to
    \emph{Dialogue}.
    \item \textbf{Length} $\in$ \{Short, Medium, Long\}: based on
    character count ($<$10, 10--29, $\geq$30, respectively).
    \item \textbf{Code-switching} $\in$ \{Yes, No\}: set to
    \emph{Yes} if the transcription contains any Latin-alphabet
    token, otherwise \emph{No}.
\end{itemize}

\noindent\textbf{Proverb detection.}
Taiwanese proverbs typically exhibit a two-clause parallel
structure. We split each transcription at its central punctuation
and require exactly two non-empty clauses of near-equal unit
length ($|c_1 - c_2| \leq 1$, counting Han characters and
hyphenated Tâi-lô units); otherwise the candidate is rejected.
The remaining candidates are scored by a lightweight weighted
heuristic that rewards parallelism cues---positional token
alignment, shared leading tokens, idiomatic markers (e.g.,
\begin{CJK*}{UTF8}{bsmi}\emph{不如}\end{CJK*}, 
\begin{CJK*}{UTF8}{bsmi}\emph{愈\ldots 愈\ldots}\end{CJK*}, 
and cross-clause lexical
repetition---while penalizing personal pronouns that signal
colloquial speech. A transcription is labeled \emph{Proverb} if
its score exceeds a fixed threshold (0.65).

\section{Experimental Setup}
\label{sec:setup}
 
\subsection{Dataset: TAT-MOE}
We conduct all experiments on the TAT-MOE corpus, a Taiwanese
Hokkien speech dataset containing 146 hours of training speech, with additional development and test splits (see Table~\ref{tab:dataset}). The corpus is characterized by frequent
code-switching (primarily with Mandarin and English) and diverse
speaking styles, ranging from colloquial dialogues to formal
article readings.

\noindent\textbf{Data cleaning.}
We apply two filtering steps to the raw transcriptions before
training. First, we remove utterances whose transcription contains
only a single character, as these provide insufficient context for
the model to learn meaningful acoustic-linguistic mappings. Second,
we discard prompt-card metadata entries (i.e., transcriptions
containing the placeholder text ``\begin{CJK*}{UTF8}{bsmi}\emph{提示卡編號}\end{CJK*}''
), which are
recording-session artifacts rather than genuine speech content.
After cleaning, the dataset is split into training, development,
and test sets following the official partition, with statistics
summarized in Table~\ref{tab:dataset}.
 
\begin{table}[h]
\centering
\caption{TAT-MOE dataset statistics (after cleaning). Numbers denote utterance counts except Hours.}
\label{tab:dataset}
\setlength{\tabcolsep}{14pt}
\begin{tabular}{lccc}
\hline
\textbf{Domain} & \textbf{Train} & \textbf{Dev} & \textbf{Test} \\ \hline
Dialogue & 77,424 & 12,539 & 12,548 \\
Article  &  2,701 &    441 &    282 \\
Proverb  &    578 &    134 &    100 \\
Title    &    136 &    120 &    132 \\ \hline
\# Utterances & 80,839 & 13,234 & 13,062 \\
Hours        & 146.24 & 24.23  & 21.87  \\ \hline
\end{tabular}
\end{table}
 
\subsection{Implementation Details}
We set the LoRA rank $r=16$ and $\alpha=32$, applied to the
\texttt{all-linear} modules of both the audio encoder and decoder,
yielding [14.9]M trainable parameters (approximately [2.5]\% of the
0.6B backbone). Fine-tuning is
performed with a learning rate of $5 \times 10^{-5}$ using the
AdamW optimizer with a maximum gradient norm of 1.0. Models are
trained for 15,000 steps
on NVIDIA A10
GPUs in bfloat16 precision. The sequence length is limited to 512
tokens, and decoding uses greedy search for both Qwen3-ASR-0.6B
variants. Whisper-large-v3 uses the same LoRA setup ($r=16$, $\alpha=32$,
  all-linear, 28.8M params, 1.9\% of 1.54B) and protocol (lr
  $1\times10^{-4}$, greedy decoding, 128 max tokens), trained on
  the plain transcript only since it cannot condition on structured
  context.
 
\subsection{Evaluation Metrics}
The primary metric is \textbf{Character Error Rate (CER)}. As transcriptions mix Han and Tâi-lô (Latin-script) text, we apply
NFKC normalization and strip punctuation before computing edit
distance for cross-script consistency. To assess
whether the improvement of our method over the baseline is
statistically significant, we perform a paired
$t$-test over all per-utterance CER values on the test set,
complemented by a Wilcoxon signed-rank test and a paired bootstrap
($10{,}000$ resamples) confidence interval.

\subsection{LLM-Generated Context Baseline}
\label{sec:llm_context}
To compare our rule-based prefix against the original
LLM-generated reasoning paradigm ~\cite{deng2026cotasr}, we
construct an alternative training set in which the
\texttt{<CONTEXT>} block is generated by a large LLM rather than
by our heuristics. Following the original recipe, we prompt
Qwen2.5-14B-Instruct\footnote{We use the AWQ-quantized variant to
fit within a single 24\,GB GPU; the choice of context generator
does not affect our main conclusion.} with a ``high-fidelity context
synthesizer'' instruction adapted to Taiwanese: given a
ground-truth transcription, the LLM produces a 2--3 sentence
Mandarin description identifying the scenario, key entities, and
speaking style, wrapped as
\texttt{<CONTEXT>$\ldots$</CONTEXT>}. The original transcription
is then appended verbatim inside \texttt{<TRANSCRIPT>$\ldots$
</TRANSCRIPT>}, so the LLM cannot alter the target text. We apply
this to the training and development sets and fine-tune
Qwen3-ASR-0.6B under the identical protocol (15{,}000 steps, same
hyperparameters) as our rule-based model, ensuring a fair
comparison.

\section{Main Results}
\label{sec:results}
 
\subsection{Comparative Performance}
Table~\ref{tab:main_results} summarizes our main results.
Fine-tuning Qwen3-ASR-0.6B with LoRA on both the audio encoder and
decoder (B2) reduces the test CER to 14.09\%. Building on B2, our
LSCoT-ASR further reduces the test CER to \textbf{12.48\%},
an 11.4\% relative improvement over B2. This improvement is
statistically significant: a paired $t$-test over all 13{,}062
test utterances yields $t=14.3$, $p<0.001$, corroborated by a
Wilcoxon signed-rank test ($p<0.001$) and a paired bootstrap 95\%
confidence interval of $[1.39, 1.83]$ for the mean per-utterance
CER reduction. Notably, this 0.6B-parameter model reaches CER comparable to the
fine-tuned Whisper-large-v3 (12.54\%) with less than 40\% of its
parameters, though absent a formal equivalence test we treat this
as suggestive rather than conclusive parity. For reference, Table~\ref{tab:main_results}
also lists previously reported results on TAT-MOE, including the
dedicated Taiwanese ASR framework CLiFT-ASR \cite{sung-etal-2025-clift}.
As these numbers may follow a different evaluation setup, they are
included for reference rather than direct comparison.
 
\begin{table}[h]
\centering
\caption{Main result comparison on TAT-MOE (CER \%).
Results marked $\dagger$ are cited from \cite{sung-etal-2025-clift};
the remaining results are from our own experiments. Note that
cited results may use a different evaluation setup and are listed
for reference only.}
\label{tab:main_results}
\begin{tabular}{lcc}
\hline
\textbf{Method} & \textbf{Params} & \textbf{Test CER (\%)} \\ \hline
\multicolumn{3}{l}{\textit{Cited prior systems}$^\dagger$} \\
Zipformer$^\dagger$            & 65M   & 45.82 \\
Whisper-base$^\dagger$         & 74M   & 24.02 \\
HuBERT-base$^\dagger$          & 96M   & 24.49 \\
HuBERT-base-cmn$^\dagger$      & 96M   & 22.41 \\
CLiFT-ASR$^\dagger$            & 96M   & 20.94 \\
Whisper-small$^\dagger$        & 244M  & 18.68 \\
\hline
\multicolumn{3}{l}{\textit{Our experiments}} \\
Whisper-large-v3 (zero-shot)        & 1.55B & 72.93 \\
Qwen3-ASR-0.6B (zero-shot)          & 0.6B  & 73.68 \\
Whisper-large-v3 (fine-tuned)       & 1.55B & 12.54 \\
Qwen3-ASR-0.6B (fine-tuned) (B2)                & 0.6B  & 14.09 \\
\textbf{LSCoT-ASR (Ours)} & \textbf{0.6B} & \textbf{12.48} \\
\hline
\end{tabular}
\end{table}

\subsection{Per-domain Analysis}
Table~\ref{tab:per_domain} breaks down test CER by domain.
LSCoT-ASR improves all four domains, with the largest relative
gains in the structurally distinctive \emph{Article} ($-$15.6\%)
and \emph{Proverb} ($-$13.8\%) categories, where a coherent output
style benefits most from the structured prefix. The dominant
\emph{Dialogue} domain improves by 11.4\% and, given its share of
the test set, contributes most to the overall reduction.

We further analyze performance on code-switched utterances
(Table~\ref{tab:codeswitch}). These utterances are by far the
hardest, with B2 reaching 45.10\% CER; LSCoT-ASR reduces this to 38.99\%,
a 6.10-point absolute improvement---the largest of any subset.
This suggests that the structured prefix is particularly helpful
for mixed-language input, though with only 113 utterances
(Table~\ref{tab:codeswitch}) this trend warrants further
confirmation.
 
\begin{table}[h]
\centering
\caption{Per-domain CER breakdown on test set.}
\label{tab:per_domain}
\setlength{\tabcolsep}{4pt}
\begin{tabular}{lcccc}
\hline
\textbf{Method} & \textbf{Dialogue} & \textbf{Article} & \textbf{Proverb} & \textbf{Title} \\
                & (12,548) & (282) & (100) & (132) \\ \hline
B2      & 13.77 & 20.75 & 13.96 & 30.11 \\
\textbf{LSCoT-ASR} & \textbf{12.20} & \textbf{17.52} & \textbf{12.04} & \textbf{28.15} \\
\hline
$\Delta$ rel.   & $-$11.4\% & $-$15.6\% & $-$13.8\% & $-$6.5\% \\
\hline
\end{tabular}
\end{table}

\begin{table}[h]
\centering
\caption{CER by code-switching presence on the test set.
Code-switched utterances are the hardest category, where LSCoT-ASR
yields the largest absolute gain.}
\label{tab:codeswitch}
\setlength{\tabcolsep}{2pt}
\begin{tabular}{lcccc}
\hline
\textbf{Subset} & \textbf{\ Samples} & \textbf{B2} & \textbf{LSCoT-ASR} & \textbf{$\Delta$ abs} \\ \hline
With code-switching    & 113    & 45.10 & 38.99 & $-$6.10 \\
Without code-switching & 12{,}949 & 13.82 & 12.25 & $-$1.57 \\
\hline
\end{tabular}
\end{table}
\vspace{-3pt}
\begin{figure*}[!t]
    \centering
    \includegraphics[width=0.8\textwidth]{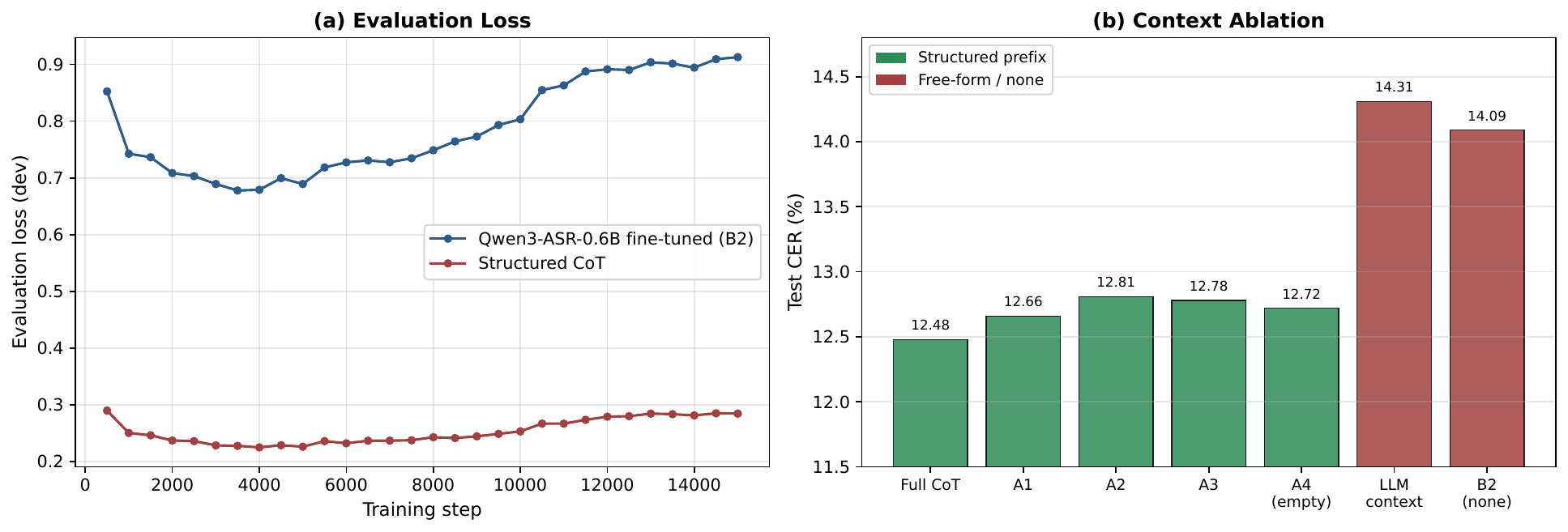}
    \caption{(a) Development-set evaluation loss for B2 versus
    LSCoT-ASR over 15,000 training steps; B2 overfits after
    step 4,000 while LSCoT-ASR remains stable. (b) Test CER under
    different context contents: all structured-prefix variants
    (including the empty one) cluster near 12.5\%, whereas
    free-form LLM context and the no-context baseline exceed 14\%.}
    \label{fig:analysis}
\end{figure*}

\section{Ablation Studies}
\label{sec:ablation}

To isolate what drives the improvement, we train variants that
modify only the \texttt{<CONTEXT>} block, keeping architecture,
data, and training fixed (Table~\ref{tab:ablation_cot}). Three
observations emerge. First, \textbf{reducing the context to a
single dimension} (A1, A2) or \textbf{using random tags} (A3)
keeps CER within a narrow band (12.66--12.81\%), only marginally
above the full method (12.48\%). Second, \textbf{an empty context
placeholder} (A4) achieves 12.72\% CER---nearly identical to the
full method and far better than the no-context baseline (14.09\%),
indicating the benefit arises from the \emph{structural act} of
emitting a fixed prefix, not from the meaning of the tags.

Third, we test the opposite extreme: \textbf{rich, free-form
context generated by a 14B LLM}, following the original CoT-ASR
recipe ~\cite{deng2026cotasr}. Surprisingly, this performs
\emph{worse} (14.31\%) than even the no-context baseline. We attribute this to the difficulty of conditioning on 
open-ended free-form context: learning complex input-output 
dependencies between rich generated reasoning and the 
transcription target requires more training data than 
available in this low-resource setting. Taken together with the empty-context
result, this shows that for low-resource ASR a short, consistent
structural prefix is not merely sufficient but \emph{preferable}
to rich generated content---the structure, not the semantics,
carries the benefit.
 
\begin{table}[h]
\centering
\caption{Ablation study on context content. All variants are
trained for 15{,}000 steps under identical settings.}
\label{tab:ablation_cot}
\setlength{\tabcolsep}{4pt}
\begin{tabular}{llc}
\hline
\textbf{Variant} & \textbf{Context Content} & \textbf{CER (\%)} \\ \hline
LSCoT-ASR & Domain + Length + Code-Switching & 12.48 \\
A1        & Length Only          & 12.66 \\
A2        & Code-Switching Only  & 12.81 \\
A3        & Random Tags          & 12.78 \\
A4        & Empty context placeholder & 12.72 \\ \hline
\multicolumn{2}{l}{LLM-generated context (Qwen2.5-14B)} & 14.31 \\
\multicolumn{2}{l}{No context (B2 baseline)} & 14.09 \\ \hline
\end{tabular}
\end{table}
 
\section{Analysis \& Discussion}

\subsection{Why Does LSCoT-ASR Work?}
Our ablations rule out semantic content as the source of the
improvement; we now examine \emph{how} the structural prefix helps.

\textbf{Implicit regularization.} Fig.~\ref{fig:analysis}(a)
compares the development-set loss of B2 and LSCoT-ASR over
training. Two patterns are evident. B2 reaches its minimum
evaluation loss around step 4{,}000 and then steadily rises,
indicating overfitting to the limited training data. In contrast,
LSCoT-ASR maintains a consistently lower and far flatter
evaluation loss throughout training. Requiring the model to emit a
fixed structured prefix before every transcription acts as an
auxiliary constraint that regularizes training, mitigating
overfitting in this low-resource regime. Fig.~\ref{fig:analysis}(b)
summarizes the context ablation: every variant carrying a
\emph{structured} prefix---including the empty one---clusters near
12.5\% CER, whereas free-form LLM context and the no-context
baseline both exceed 14\%, visually reinforcing that the structure,
not the content, drives the gain. A limitation: systems are compared at the final checkpoint, not
each model's best development checkpoint; since B2 overfits
earlier (step $\sim$4,000), an early-stopped B2 could narrow this
gap.

\subsection{Generalizability}
Our results suggest that the reason-before-transcribe structure
itself---not the semantic content of the context---is the key
driver of improvement, making a lightweight structural prefix
preferable to rich LLM-generated reasoning without LLM annotation.
This is specific to the low-resource, small-backbone setting;
rich reasoning may still help on high-resource languages with
capable generators~\cite{deng2026cotasr}. Two limitations remain:
a single 14B generator/prompt format, and validation on a single
corpus and backbone. Related work has explored contextual cues via
language modeling~\cite{guo2026coala} and biasing~\cite{liu2025prime}.
\vspace{-4pt}

\section{Conclusion}
This paper presents LSCoT-ASR, a rule-based alternative to
LLM-generated reasoning for low-resource ASR, reducing CER from
14.09\% to 12.48\% on Taiwanese Hokkien---comparable to a fine-tuned
1.55B Whisper-large-v3 (12.54\%) with less than 40\% of the
parameters. Controlled ablations show the benefit stems from the
structural pattern, not semantic content: an empty placeholder
performs nearly as well as the full method, while rich LLM-generated
context performs worse than no context at all. This shows the
reason-before-transcribe structure itself---an implicit regularizer,
not a reasoning vehicle---is the key driver of improvement.

\bibliographystyle{IEEEtran}

\bibliography{mybib}

\end{document}